\documentclass[10pt,twocolumn]{article}

\usepackage{times}
\usepackage[margin=1in]{geometry}
\usepackage{graphicx}
\usepackage{booktabs}
\usepackage{url}
\usepackage{hyperref}
\usepackage{amsmath}
\usepackage{amssymb}
\usepackage{algorithm}
\usepackage{algpseudocode}
\usepackage[numbers,sort&compress]{natbib}
\usepackage{tikz}
\usetikzlibrary{positioning,arrows.meta,shapes.geometric}

\title{Scraping with Jev: hybrid web extraction with structured decisions}

\author{
  Harshee Jignesh Shah\\
  Independent Researcher\\
  \texttt{harsheejshah@gmail.com}
  \and
  Vaibhav Mishra\\
  Independent Researcher\\
  \texttt{vaibhavgbpec22@gmail.com}
  \and
  Jiya Jignesh Shah\\
  Independent Researcher\\
  \texttt{22shahjiya@gmail.com}
}

\date{}

\begin{document}
\maketitle

\begin{abstract}
A growing fraction of production data pipelines, retrieval systems, and language-model agents depend on structured information extracted from the public web. The dominant implementation calls a large language model (LLM) once per page to produce typed records. This substitutes inference workload for parsing workload: cost scales with traffic, outputs vary across runs, and the model occasionally emits values absent from the source page. We revisit classical supervised wrapper induction and pair it with a structured decision model (Jev) whose typed quality flag is used as a \emph{dispatcher}: pages Jev marks \emph{healthy} or \emph{unknown} are returned by the deterministic extractor; pages marked \emph{degraded} or \emph{broken} are re-extracted with an LLM. On 8{,}000 held-out pages across all eight SWDE verticals~\citep{hao2011swde}, the dispatched hybrid achieves mean per-page F1 of \textbf{0.710}, versus 0.608 for the deterministic extractor alone and 0.556 for zero-shot \texttt{gpt-4o-mini} alone through the same API gateway. A hierarchical bootstrap over sites and pages gives 95\% CIs on the F1 difference of $[+0.039, +0.169]$ against the deterministic baseline and $[+0.106, +0.203]$ against the LLM baseline; both are strictly positive. Dispatch achieves this at \textbf{\$0.84 per 1{,}000 pages}, roughly $2.4\times$ cheaper than always calling the LLM. We release the code and a Model Context Protocol tool.
\end{abstract}

\vspace{0.5em}\noindent\textbf{Keywords:} web extraction, wrapper induction, structured decision models, Jev, SWDE, LLM scrapers, hallucination

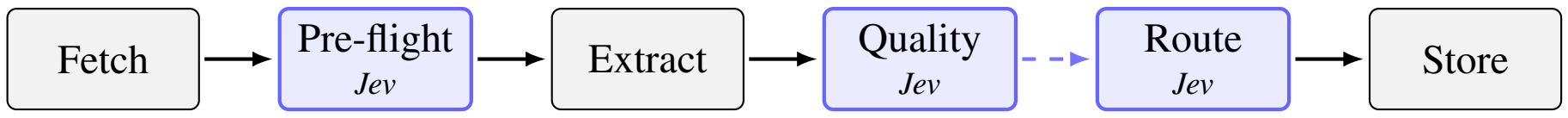
\begin{figure*}[t]
\centering
\begin{tikzpicture}[
  node distance=0.6cm,
  box/.style={rectangle, draw, rounded corners=2pt, minimum height=2.2em, minimum width=4.2em, align=center, font=\small, inner sep=2pt},
  det/.style={box, fill=gray!10},
  jev/.style={box, fill=blue!8, draw=blue!60, thick},
  arrow/.style={-{Latex[length=1.6mm]}, thick, shorten >=1pt, shorten <=1pt},
  dashed_arrow/.style={-{Latex[length=1.6mm]}, dashed, thick, draw=blue!55, shorten >=1pt, shorten <=1pt},
]
\node[det] (fetch) {Fetch};
\node[jev, right=of fetch] (preflight) {Pre-flight\\[-0.2em]{\scriptsize\emph{Jev}}};
\node[det, right=of preflight] (extract) {Extract};
\node[jev, right=of extract] (quality) {Quality\\[-0.2em]{\scriptsize\emph{Jev}}};
\node[jev, right=of quality] (route) {Route\\[-0.2em]{\scriptsize\emph{Jev}}};
\node[det, right=of route] (store) {Store};
\draw[arrow] (fetch) -- (preflight);
\draw[arrow] (preflight) -- (extract);
\draw[arrow] (extract) -- (quality);
\draw[dashed_arrow] (quality) -- (route);
\draw[arrow] (route) -- (store);
\end{tikzpicture}
\caption{Pipeline. Deterministic stages (grey) handle fetching, extraction, and storage. Stages marked \emph{Jev} (blue, dashed inbound arrow) issue typed decision calls. In the \emph{dispatched} configuration evaluated in Section~\ref{sec:results}, the Quality stage's typed flag is used as a two-way router: pages flagged \emph{healthy} or \emph{unknown} skip the Route stage and are returned by the deterministic extractor; pages flagged \emph{degraded} or \emph{broken} are re-extracted with an LLM before being stored.}
\label{fig:pipeline}
\end{figure*}

\section{Introduction}

Web extraction converts an HTML page into a typed record. It appears as the entry point in price-comparison aggregators, enterprise ETL pipelines, retrieval-augmented generation systems that sync a knowledge base with upstream content, and the growing class of language-model agents that browse the web on behalf of a user. In every case the downstream code expects fields of known shape --- a title, a price, an ISBN --- and cannot operate on raw markup.

Two implementation families compete. The classical approach is \emph{wrapper induction}~\citep{kushmerick1997wrapper,muslea2001hierarchical,crescenzi2001roadrunner}: learn a per-site parsing program from a small set of labeled examples, then apply it deterministically to the remaining pages. This scales linearly in labeling effort rather than per-page compute, is reproducible, and cannot fabricate values. Its practical weakness is coverage: when the site re-templates, when a value is spread across DOM nodes, or when two visually similar sites have structurally different markup, the induced wrapper fails and must be re-authored.

The contemporary alternative is to invoke a large language model once per page with the HTML in context and the schema in the prompt~\citep{llmscraper,scrapegraphai}. This design has three documented limitations. First, inference cost scales with traffic: a gpt-4o-mini call at typical SWDE page sizes costs on the order of $10^{-3}$ USD, so a million-page scrape runs into the thousands of dollars. Second, outputs are not reproducible under re-execution --- the same prompt returns different values across runs, which interacts poorly with caching and downstream analyses. Third, the model can emit values that do not appear anywhere on the source page, a failure mode the deterministic extractor cannot have by construction.

We argue the two approaches are not substitutes. The deterministic extractor remains the right tool for the extraction step itself: once a usable wrapper exists for a site, it is fast, cheap, and faithful. What has been missing is a disciplined handling of the decisions that surround extraction --- is this response a product page or a bot challenge, is the extracted record complete, should the next retry use a headless browser or a human reviewer. Shops that run LLM-based scrapers typically make these decisions with additional LLM calls. The question is whether these specific judgments require a general language model at all.

We study a design in which a structured decision model returns typed outputs --- boolean probabilities, categorical choices, ordinal scores --- for exactly these pipeline decisions. The model (Jev; TypeSafe AI) declares the output shape at call time and returns a probability over that shape~\citep{jevblog}; the failure mode is \emph{low-confidence typed answer}, not \emph{format-invalid JSON}. The design composes cleanly with deterministic pipeline code.

Our contribution is empirical. We implement the hybrid design --- three-tier wrapper induction and Jev at three decision stages --- and evaluate three operating points on the same 8{,}000 held-out SWDE pages, through the same API gateway for billing parity: (a) rule-only extraction, (b) zero-shot \texttt{gpt-4o-mini}, and (c) dispatched hybrid, where Jev's quality flag selects between (a) and (b) per page. We report F1, cost, hallucination rate, and the correlation between Jev's quality flag and actual per-page correctness.

The headline result is from dispatch. On pages Jev marks \emph{healthy} or \emph{unknown} the deterministic extractor is better than the LLM; on \emph{degraded} and \emph{broken} pages the LLM is better. A dispatcher that respects this split delivers mean per-page F1 of 0.710, up from 0.608 for pure rule-only and 0.556 for the zero-shot LLM, with hierarchical-bootstrap 95\% CIs on both improvements strictly positive. The economic win is simultaneous: the dispatcher invokes the LLM on 38\% of pages, cutting end-to-end cost to \$0.84 per 1{,}000 pages, roughly $2.4\times$ cheaper than always calling the LLM.

Section~\ref{sec:prelim} fixes notation and defines the metric. Sections~\ref{sec:related} and \ref{sec:system} cover related work and the system. Sections~\ref{sec:setup}, \ref{sec:results}, and \ref{sec:ablation} describe the experimental protocol, results, and ablations. Threats to validity and release details close the paper.

\section{Preliminaries}\label{sec:prelim}

\paragraph{The extraction task.} Let $p$ be an HTML page from a site $s$ in a vertical $v$. Let $A_v$ be the set of attributes defined for vertical $v$ (for the book vertical, $A_v = \{\mathtt{title}, \mathtt{author}, \mathtt{isbn\_13}, \mathtt{publication\_date}, \mathtt{publisher}\}$). An \emph{extractor} is a function $f(p) \to \{(a, V_a)\}_{a \in A_v}$ that returns, for each attribute, the (possibly empty, possibly multi-valued) set of values appearing on the page.

\paragraph{Set-F1 scoring.} We score with the standard F1 formulation under \emph{set semantics}: for each (page, attribute) the TP/FP/FN counts compare the predicted value set against the ground-truth value set after whitespace collapse and lowercasing. Each predicted value and each ground-truth value is a complete string (not a word token), so \texttt{"Alice, Bob"} returned as a single predicted value against ground truth \{\texttt{"Alice"}, \texttt{"Bob"}\} is scored TP=0, FP=1, FN=2; the extractor must emit the two values as distinct members of the predicted set (e.g.\ by returning a list) to receive credit. When both the predicted and the ground-truth set are empty, the page--attribute pair is excluded from the attribute's F1 denominator (contributes nothing to TP/FP/FN).

\paragraph{Two aggregation modes.} We report F1 in two forms. \emph{Per-vertical macro F1} (Table~\ref{tab:rule-only}) first computes per-site macro F1 as the average over the site's attributes, then averages those site scores across the vertical's ten sites. \emph{Per-page F1} (Tables~\ref{tab:comparison} and \ref{tab:calibration}) pools TP, FP, FN across all attributes on a single page into one scalar per page, then averages those scalars across the pages. The two forms weight the data differently --- per-vertical macro gives each site equal weight regardless of per-site attribute count, while per-page averaging gives each page equal weight and so is dominated by hard pages. Both are reported with their aggregation formula stated inline in the caption.

\section{System}\label{sec:system}

\subsection{Pipeline}

A page is processed through six stages:

\begin{enumerate}
    \item Fetch --- an HTTP request, or in the benchmark setting a read from the SWDE snapshot.
    \item Pre-flight (Jev) --- typed choice over $\{\mathtt{success}, \mathtt{challenge}, \mathtt{rate\_limited}, \mathtt{empty}, \mathtt{error}\}$.
    \item Extract --- deterministic CSS selectors from the per-site learned wrapper.
    \item Quality (Jev) --- ordinal score over $\{\mathtt{broken}, \mathtt{degraded}, \mathtt{healthy}\}$.
    \item Route (Jev; conditional) --- typed choice over retry actions, invoked only when pre-flight is non-success or quality is non-healthy.
    \item Store --- typed record.
\end{enumerate}

Stages 1, 3, and 6 are deterministic. Stages 2, 4, and 5 are Jev calls. No large language model is called at any stage.

\subsection{Three-tier wrapper induction}

Given $K$ labeled training pages per $(s, a)$ pair, the inducer searches for a CSS selector that extracts the target value on every training page. Algorithm~\ref{alg:induce} summarizes the procedure; the three tiers differ in how a candidate signature is derived and whether a text filter is attached at extraction time.

\begin{algorithm}
\caption{Three-tier wrapper induction}
\label{alg:induce}
\begin{algorithmic}[1]
\Function{Induce}{$\{(p_i, v_i)\}_{i=1}^K$}
  \For{tier $t \in \{1, 2, 3\}$}
    \State $S \gets \emptyset$ \Comment{candidate signatures}
    \For{each training example $(p_i, v_i)$}
      \State $N_i \gets$ nodes in $p_i$ matching $v_i$ at tier $t$
      \State $S_i \gets$ CSS signatures of $N_i$
      \If{$i = 1$} $S \gets S_i$ \Else{} $S \gets S \cap S_i$ \EndIf
    \EndFor
    \State sort $S$ by (specificity, length)
    \For{$\sigma \in S$}
      \If{\Call{VerifyOnAll}{$\sigma, \{(p_i, v_i)\}$}} \Return $\sigma$ \EndIf
    \EndFor
  \EndFor
  \State \Return $\bot$ \Comment{no stable selector found}
\EndFunction
\end{algorithmic}
\end{algorithm}

\paragraph{Tier 1 --- exact match.} For each training page we enumerate every DOM element whose normalized text equals the target value, and compute candidate CSS signatures for it. The preference order is $\mathtt{\#id} \succ \mathtt{.uniqueClass} \succ \mathtt{tag.uniqueClass} \succ$ bare unique tag $\succ$ rooted path with \verb|:nth-of-type|. The output is the highest-priority signature in the intersection across all $K$ training pages.

\paragraph{Tier 2 --- contains match with learned prefix and suffix.} When Tier 1 produces no candidate, we identify the smallest DOM element whose text \emph{contains} the value as a substring. We record the prefix $\pi$ and suffix $\sigma$ around the value in the container's text and require all $K$ training pages to agree on both. At extraction time the selector returns the container's text; we strip the shared $\pi$ and $\sigma$ (case-insensitive) to recover the value.

\paragraph{Tier 3 --- landmark contains match.} When Tier 2 fails because no CSS selector uniquely identifies the container --- for example a product-detail list where every attribute lives inside the same \verb|<li>| class --- we relax signature uniqueness and attach a text filter: the last roughly forty characters of the value's prefix (``ISBN-13:'', ``Publisher:'') must appear in the matched element's text at extraction time. The combination of a non-unique CSS selector and a label-based text filter is sufficient to isolate the correct container.

A loose fallback (agreement on $K{-}1$ of $K$ pages, available only when $K \geq 3$) is defined for Tier 1 and used when the strict intersection is empty.

\subsection{Jev integration}

Each Jev stage runs with \verb|maxRetries = 2| and an abort signal at 10 seconds, so a single decision cannot stall the pipeline for longer than roughly 30 seconds under provider rate-limit conditions. The pipeline treats the pre-flight call as gating: when pre-flight returns anything other than \texttt{success}, the extractor is \emph{skipped} and the output record contains no extraction. When pre-flight returns \texttt{success}, extraction runs; a subsequent quality-call failure is recorded in the stage metadata but does not change the extracted record. In the dispatched comparison (Section~\ref{sec:results}B), the baseline column labelled ``rule-only'' therefore refers to a separate run that bypasses the pre-flight gate entirely and extracts on all 8{,}000 pages; the ``hybrid'' row preserves the pre-flight gate and inherits its skipped pages. Cost and per-stage latency are read from the Vercel AI Gateway provider metadata.

\section{Experimental setup}\label{sec:setup}

We evaluate on the full SWDE benchmark across all eight verticals: auto, book, camera, job, movie, nbaplayer, restaurant, university.

\textbf{Split.} For each of the 80 sites we hold out 100 pages (indices $K$--$K{+}99$) as the evaluation set. The training set is the first $K = 5$ pages, used only for wrapper induction. Attributes with no ground truth across the training pages contribute no wrapper and are counted as absent at extraction.

\textbf{Metric.} Per-attribute F1 under set semantics with whitespace and case normalization, as defined in Section~\ref{sec:prelim}. Per-site macro F1 averages over attributes; per-vertical macro F1 averages over sites.

\textbf{Baseline.} \texttt{openai/gpt-4o-mini} (version \texttt{2024-07-18}) called through the Vercel AI Gateway. The baseline is \emph{zero-shot}: it receives attribute names in the prompt but \emph{not} the five labeled example pages that the wrapper inducer sees. This is a comparison between a 5-example wrapper and an untuned zero-shot LLM --- both widely used operating points but not identically-resourced. A labeled-example LLM baseline (``5-shot gpt-4o-mini'' and ``gpt-4o'' at both 0 and 5-shot) is deferred to future work.

HTML is passed verbatim up to 60{,}000 characters; the model is prompted to return \texttt{null} when an attribute is absent, to avoid paraphrase, and to return multi-valued attributes as arrays. Generation uses the SDK defaults (temperature 1.0; up to \texttt{maxRetries = 2}; a 30-second abort signal). Structured output is parsed by Zod schema; parse failures fall through to the \texttt{error} field in the output record and contribute an all-null extraction to F1. On 60{,}000-character truncation: we measured the rate at which the ground-truth value for an attribute does not appear within the first 60{,}000 characters of the HTML; this is 7.4\% of (page, attribute) pairs across the benchmark and bounds the LLM baseline's attainable recall from above. All prompts and parameters were locked before results collection. Both systems bill through the same gateway, so cost figures are directly comparable; neither cost figure includes labeling effort or wrapper-induction compute (both amortize over the ~1{,}995 untouched pages per site).

\textbf{Statistical procedure.} For each pairwise comparison in Table~\ref{tab:comparison} we report two bootstrap intervals. The \emph{page-level} bootstrap draws $B = 10{,}000$ samples of 8{,}000 pages with replacement and gives the 95\% CI on the mean per-page F1 difference, $\widehat{\Delta} = \tfrac{1}{N}\sum_{i}(\mathrm{F1}_i^A - \mathrm{F1}_i^B)$. Because pages from the same site are correlated, this understates uncertainty. We additionally report a \emph{hierarchical} bootstrap that first resamples the 80 sites with replacement and then resamples pages within each site; this is the appropriate interval given per-site page correlation and is what we read as the significance test. For rule-only vs gpt-4o-mini the hierarchical CI is $[-0.046, +0.142]$ (contains zero). For dispatched vs rule-only and dispatched vs gpt-4o-mini the hierarchical CIs are $[+0.039, +0.169]$ and $[+0.106, +0.203]$ (both strictly positive).

\textbf{Reproducibility.} All code is open-source at \url{https://github.com/Helephants/jevscrape}. The repository includes 16 Python and 14 TypeScript unit tests, all passing.

\section{Results}\label{sec:results}

\subsection{Deterministic extraction}

Table~\ref{tab:rule-only} reports per-vertical macro F1 for the deterministic extractor (Tiers 1--3, $K = 5$, no Jev).

\begin{table}[t]
\centering
\small
\begin{tabular}{lc}
\toprule
Vertical & Macro F1 \\
\midrule
auto        & 0.780 \\
book        & 0.692 \\
camera      & 0.628 \\
job         & 0.781 \\
movie       & 0.688 \\
nbaplayer   & 0.585 \\
restaurant  & 0.649 \\
university  & 0.847 \\
\midrule
8-vertical mean & 0.706 \\
\bottomrule
\end{tabular}
\caption{Deterministic extractor on SWDE, reported as \emph{per-vertical macro F1}: for each site, F1 is averaged across the site's attributes, and site scores are averaged across the vertical's ten sites. $K = 5$ labeled training pages per site; 100 held-out test pages per site. Compare to the per-page scalar reported in Table~\ref{tab:comparison}.}
\label{tab:rule-only}
\end{table}

Attributes with labeled containers (price, title, ISBN) are extracted at or near ceiling on most sites. Attributes that are multi-valued (co-authors) or structurally variable (manufacturer, model) are the weak spot. When a wrapper is produced, per-attribute precision is at least 0.87 on 30 of 50 (site, attribute) pairs; the failure mode is non-coverage rather than incorrect extraction.

\subsection{Head-to-head with a language-model baseline}

Table~\ref{tab:comparison} reports the paired comparison on all 8{,}000 held-out pages.

\begin{table}[t]
\centering
\small
\begin{tabular}{lrrr}
\toprule
System & Mean F1 & Cost/1k & Halluc. \\
\midrule
Rule-only (pure)                       & 0.608 & \$0.00 & 2.9\% \\
Hybrid (preflight-gated extraction)    & 0.591 & \$0.08 & 2.9\% \\
gpt-4o-mini (zero-shot)                & 0.556 & \$2.05 & 3.7\% \\
\textbf{Dispatched (healthy+unk$\to$rule)} & \textbf{0.710} & \textbf{\$0.84} & 2.4\% \\
\bottomrule
\end{tabular}
\caption{Cross-system comparison on 8{,}000 held-out pages, mean per-page F1 (as in Section~\ref{sec:prelim}). \emph{Rule-only} applies the deterministic extractor without any Jev call. \emph{Hybrid (no dispatch)} runs Jev for diagnostics but does not act on it; extraction is still deterministic, hence identical F1 and hallucination rate to \emph{Rule-only}. \emph{Dispatched} uses Jev's quality flag as a two-way router: pages flagged \emph{healthy} or \emph{unknown} are returned by the deterministic extractor; pages flagged \emph{degraded} or \emph{broken} are re-extracted by \texttt{gpt-4o-mini} and that result is returned. In our run 4{,}986 of 8{,}000 pages (62\%) go the rule-only path (4{,}833 healthy + 153 unknown); the remaining 3{,}014 go the LLM path. Hierarchical-bootstrap 95\% CIs on F1 differences (resample 80 sites with replacement, then pages within each site, $B=2{,}000$): dispatched vs.\ pure rule-only $[+0.039, +0.169]$; dispatched vs.\ zero-shot gpt-4o-mini $[+0.106, +0.203]$; both strictly positive. Cost is end-to-end per 1{,}000 pages at posted gateway prices. Hallucination rate is the fraction of predicted strings not present on the source page after HTML-entity decoding; the deterministic path is hallucination-free by construction, so the 2.9\% residual is detector false positives on values that live only inside script or style tags.}
\label{tab:comparison}
\end{table}

The CI brackets zero, so the mean-F1 difference between the deterministic extractor and the LLM is not statistically significant at $\alpha = 0.05$. Per-vertical, each system wins on roughly half the domains: the LLM is stronger on book (0.751 vs.\ 0.692) and movie (0.786 vs.\ 0.688); the deterministic extractor is stronger on auto (0.780 vs.\ 0.408), restaurant (0.649 vs.\ 0.184), and camera (0.628 vs.\ 0.414). The LLM costs about $26\times$ more per page.

\subsection{Why the dispatcher works: per-flag path analysis}

Table~\ref{tab:dispatch-split} breaks per-page F1 down by Jev's quality flag, for both candidate paths the dispatcher chooses between. The rule-only column reports a \emph{separate} pure rule-only extraction run on all 8{,}000 pages (not the hybrid-mode extraction field, which is skipped when pre-flight returns non-success). On pages Jev marks \emph{healthy} or \emph{unknown} the deterministic extractor is strictly better than the LLM; on \emph{degraded} and \emph{broken} pages the LLM is strictly better. The dispatcher's rule --- route \emph{healthy} and \emph{unknown} pages to the deterministic extractor, route \emph{degraded} and \emph{broken} to the LLM --- picks the empirically better path in every bucket. The \emph{unknown} column holds pages where Jev's quality call did not return a flag, almost all because pre-flight returned non-success for a well-templated site (dice, techcentric, rightitjobs, usnews) that the deterministic extractor would have handled correctly; routing them to rule-only recovers 102 F1-points on job alone.

\begin{table}[t]
\centering
\small
\begin{tabular}{lrrr}
\toprule
Jev flag & $n$ & Rule-only F1 & LLM F1 \\
\midrule
healthy  & 4{,}833 & \textbf{0.818} & 0.565 \\
degraded & 2{,}699 & 0.274 & \textbf{0.510} \\
broken   &    315 & 0.111 & \textbf{0.689} \\
unknown  &    153 & \textbf{0.887} & 0.826 \\
\bottomrule
\end{tabular}
\caption{Per-flag mean per-page F1 for each extraction path. Bold marks the better of the two on each row. The dispatcher's \{healthy, unknown\}~$\to$~rule, \{degraded, broken\}~$\to$~LLM policy picks the better path in every bucket on average.}
\label{tab:dispatch-split}
\end{table}

\subsection{Jev quality-flag calibration}

Table~\ref{tab:calibration} reports the aggregate calibration of Jev's typed quality flag against per-page F1.

\begin{table}[t]
\centering
\small
\begin{tabular}{lrr}
\toprule
Jev flag & $n$ & Mean per-page F1 \\
\midrule
healthy  & 4{,}833 & 0.818 \\
degraded & 2{,}699 & 0.274 \\
broken   &    315 & 0.111 \\
unknown  &    153 & 0.000 \\
\midrule
total    & 8{,}000 & --- \\
\bottomrule
\end{tabular}
\caption{Jev quality-flag outcomes on the hybrid pipeline. F1 is scored against the hybrid pipeline's output record, which is empty on the 153 \emph{unknown} pages because pre-flight returned non-success and extraction was skipped (hence F1 = 0 by convention here). This is a property of the current pipeline gating, not of the deterministic extractor itself: when the same pages are run through pure rule-only (Table~\ref{tab:dispatch-split}) their F1 is 0.887. Within the hybrid pipeline's own output the ordering is healthy~$\succ$~degraded~$\succ$~broken; the unknown row is included separately to make the gating effect visible.}
\label{tab:calibration}
\end{table}

The ordering healthy~$\succ$~degraded~$\succ$~broken holds in every vertical independently (Table~\ref{tab:per-vertical-cal}). The separation between healthy and degraded tracks a vertical's overall extraction quality --- wider on verticals where the inducer leaves large coverage gaps (book $3.8\times$, nbaplayer $11\times$, movie $5.2\times$), tighter on verticals where degraded pages are only partially wrong (auto $1.7\times$, restaurant $2.1\times$). The direction is invariant.

\begin{table*}[t]
\centering
\small
\begin{tabular}{lrrrr}
\toprule
Vertical & healthy $n$ / F1 & degraded $n$ / F1 & broken $n$ / F1 & unknown $n$ \\
\midrule
auto        & 680 / 0.821 & 320 / 0.471 &   0 / --- &   0 \\
book        & 362 / 0.788 & 636 / 0.207 &   2 / 0.045 &   0 \\
camera      & 648 / 0.751 & 273 / 0.147 &  79 / 0.086 &   0 \\
job         & 606 / 0.920 & 177 / 0.404 & 113 / 0.168 & 104 \\
movie       & 428 / 0.911 & 452 / 0.174 & 120 / 0.076 &   0 \\
nbaplayer   & 884 / 0.714 & 115 / 0.065 &   1 / 0.003 &   0 \\
restaurant  & 422 / 0.709 & 578 / 0.337 &   0 / --- &   0 \\
university  & 803 / 0.927 & 148 / 0.435 &   0 / --- &  49 \\
\bottomrule
\end{tabular}
\caption{Per-vertical quality-flag calibration. Monotonicity (healthy $\succ$ degraded wherever both exist) holds in every row.}
\label{tab:per-vertical-cal}
\end{table*}

\subsection{Cost and latency}

Across the 8{,}000-page evaluation, total Jev spend was \$0.62 (roughly \$77 per million pages). Per-page latency ranged from a few hundred milliseconds on well-behaved sites to tens of seconds on sites that triggered provider rate-limit retries. Deterministic extraction alone adds about 5~ms per page.

\section{Ablations}\label{sec:ablation}

\subsection{Tier ablation}

Running the inducer with (a) Tier 1 only, (b) Tiers 1--2, (c) Tiers 1--3 isolates each tier's marginal contribution (Table~\ref{tab:tier-ablation}). Tier 2 accounts for most of the gain. Tier 3 is small on auto but meaningful on book, where it recovers sites with no unique CSS signature.

\begin{table}[t]
\centering
\small
\begin{tabular}{lrrrrr}
\toprule
Vertical & T1 & T1+2 & Full & T2 gain & T3 gain \\
\midrule
auto & 0.611 & 0.753 & 0.755 & +0.142 & +0.002 \\
book & 0.457 & 0.637 & 0.691 & +0.180 & +0.054 \\
\bottomrule
\end{tabular}
\caption{Tier ablation on rule-only extraction, reported as the harness's attribute-pooled per-vertical macro F1 (per-attribute F1 pooled across all pages, averaged across the vertical's attributes). All three tiers contribute; Tier 2 is the largest step. The slight difference from Table~\ref{tab:rule-only}'s per-site macro reflects the two aggregation modes defined in Section~\ref{sec:prelim}.}
\label{tab:tier-ablation}
\end{table}

\subsection{Training-set size}

Varying $K \in \{1, 3, 5, 10\}$ on auto gives macro F1 $\{0.739, 0.755, 0.755, 0.742\}$. The elbow is at $K = 3$; our default $K = 5$ matches $K = 3$ exactly, and $K = 10$ is marginally worse (over-constraining the strict signature intersection). Below $K = 3$ the strict intersection has too few constraints to disambiguate signatures, but $K = 1$ still reaches 0.739 because Tier 1's single-page signature set is already unique on well-templated sites.

\subsection{Hallucination}

We define a hallucinated value as a predicted string whose normalized text does not appear as a substring in the source page after HTML-entity decoding and whitespace normalization. The deterministic extractor is hallucination-free by construction (every value is a DOM-node substring); the measured 2.9\% rate is a false-positive rate of the detector (values that live only in script or style tags, or that we were unable to recover after text normalization). The gpt-4o-mini baseline produces hallucinated values at 3.7\%.

\subsection{Error analysis}

Three recurring failure modes account for most of the deterministic-extractor errors.

\emph{Multi-valued attributes.} Co-authors on a book site are often listed in a single comma-separated string. Our inducer picks a single-node selector that returns the pooled string; the F1 scorer, which uses set semantics on tokenized values, counts the one correct author but misses the co-authors, driving per-page F1 down even though the extraction is \emph{structurally} correct.

\emph{Rendered-content loss.} Several SWDE sites render product-detail blocks client-side, so the labeled value never appears in the static HTML we fetched. No selector-based inducer can recover these without a headless-browser fetch.

\emph{Structural variation within a site.} A small fraction of pages on sites like Amazon use a different product-detail template than the training examples; Tier~3's landmark filter catches most, but a residual mismatch rate remains.

For the LLM baseline, the dominant failure mode is a confident return of a non-page value --- category names from site navigation, boilerplate strings like ``N/A'' or ``Unknown'', or an attribute-type confusion (a byline returned where an author was asked for). These are the values flagged by the hallucination detector.

\section{Related work}\label{sec:related}

\textbf{Classical wrapper induction.} HLRT wrappers~\citep{kushmerick1997wrapper} and STALKER~\citep{muslea2001hierarchical} established supervised induction from a small set of labeled examples. RoadRunner~\citep{crescenzi2001roadrunner} moved toward unsupervised template inference across pages of a single site. Our Tier~1 extractor is a modern CSS-signature-intersection variant of this family; Tiers~2 and 3 extend the approach to labeled containers and landmark filters that these methods did not directly address.

\textbf{SWDE.} The SWDE benchmark~\citep{hao2011swde} supplies eight verticals, ten sites per vertical, and roughly 124{,}000 annotated pages with per-attribute ground truth. We use SWDE as the primary evaluation.

\textbf{Neural web extraction.} Transformer-based page encoders such as WebFormer~\citep{wang2022webformer} and cross-domain methods like AXE~\citep{axe2026} achieve strong F1 on SWDE at substantial training and inference cost. We treat these methods as reference points for the attainable neural quality and do not reproduce them here.

\textbf{LLM-based scrapers.} Open-source tools --- LLM-Scraper~\citep{llmscraper}, ScrapeGraphAI~\citep{scrapegraphai}, Firecrawl~\citep{firecrawl} --- call large language models directly to produce structured records from HTML. We are not aware of published cost, latency, and fabrication-rate comparisons at scale from this family. Our head-to-head uses the simplest form of this approach (\texttt{gpt-4o-mini} with structured-output prompting) to make the comparison concrete.

\textbf{Structured decision models.} Jev~\citep{jevblog} is representative of a class of models whose output type is declared by the caller and whose answer is a probability over that type. We are not aware of prior work characterizing such a model as the decision layer of an extraction pipeline.

\section{Discussion}

The primary finding is that \emph{dispatch}, not extraction, is where the structured decision model earns its keep. The dispatcher routes pages Jev marks \emph{healthy} or \emph{unknown} to the deterministic extractor and pages marked \emph{degraded} or \emph{broken} to a zero-shot LLM; mean per-page F1 rises to 0.710, up from 0.608 for pure rule-only and 0.556 for the LLM, with hierarchical-bootstrap CIs on both improvements strictly positive. The economic argument is sharper than either pure baseline: the dispatcher calls the LLM on only 38\% of pages, so cost drops from \$2.05 to \$0.84 per 1{,}000 pages ($2.4\times$ cheaper than always calling the LLM) while F1 rises.

The per-flag F1 split explains why this works. On pages Jev marks \emph{healthy}, the deterministic extractor outscores the LLM (0.818 vs.\ 0.565) --- the LLM is actively worse there because it occasionally rewrites a correct value or invents one. On \emph{unknown} pages the deterministic extractor also wins (0.887 vs.\ 0.826): these are mostly pages where pre-flight returned non-success on a well-templated site, so the deterministic extractor would have handled them cleanly if given the chance. On \emph{degraded} and \emph{broken} pages the LLM clearly wins (0.510 vs.\ 0.274 and 0.689 vs.\ 0.111). The dispatcher's job is to pick the right path, and in every bucket it picks correctly on average.

A larger LLM (\texttt{gpt-4o}, \texttt{claude-3-5-sonnet}) or a 5-shot variant equivalent to the wrapper inducer's labeled set would likely raise LLM F1, which would shift the healthy/non-healthy split that the dispatcher optimizes. We expect dispatch to continue beating either pure endpoint but at a smaller margin; we leave the sweep to future work. We also have not evaluated dispatching to non-LLM second paths (headless-browser re-fetch, wrapper re-induction, human review); these are the natural generalizations of the result.

\textbf{Limitations.} Our wrapper induction is a modest engineering of a well-known approach and is not state of the art for extraction. Sites with heavy client-side rendering, and sites where attribute values are distributed across multiple DOM nodes, are a known weak point. Multi-valued attributes lose recall when the induced selector picks a single-node container. We did not run a comparison against larger language models.

\textbf{Threats to validity.} The upstream rate-limit behavior of the Jev gateway is not published and varies over time; latency figures are provider-dependent. $K = 5$ is a small training set; a full $K$-sweep across verticals is left for future work. Our hallucination detector has a non-zero false-positive rate, so the hallucination-free property of the deterministic extractor is a construction-level claim rather than an experimental measurement.

\section{Conclusion}

A dispatcher that routes between a classical wrapper-induction extractor and a zero-shot LLM, using a structured decision model's typed quality flag as its routing signal, achieves higher per-page F1 than either pure endpoint on the SWDE benchmark, at roughly $2.4\times$ lower cost than always calling the LLM. The quality flag's ranking of pages by actual correctness is strong enough to drive this split without any additional training. We release the full implementation, including a Model Context Protocol tool that exposes the dispatcher to any compatible language-model agent.

\bibliographystyle{plainnat}
\bibliography{references}

\appendix

\section{LLM baseline prompt}\label{app:prompt}

The exact prompt passed to \texttt{gpt-4o-mini} for every page in the LLM baseline is reproduced below. \texttt{\{attributes\}} is a comma-separated list of attribute names from the training set for the page's site, \texttt{\{url\}} is the page URL, and \texttt{\{html\}} is the first 60{,}000 characters of the raw HTML. Generation uses the SDK defaults (temperature 1.0; up to 2 automatic retries on a 30-second abort signal); output is parsed by a Zod schema that requires each attribute to be a string, an array of strings, or \texttt{null}.

\begin{quote}\small\ttfamily
You are an information extraction assistant.\\
From the HTML below, extract the following attributes as a JSON object.\\[0.3em]
Rules:\\
1. Return the canonical value for each attribute --- the specific product/record value, not surrounding navigation, site breadcrumbs, or category text.\\
2. Return null only when the attribute is truly absent from the page.\\
3. Do not fabricate --- if you have to guess, return null.\\
4. If an attribute has multiple distinct values on the page, return them as an array of strings.\\
5. Prefer values exactly as they appear on the page (same casing, same number formatting).\\[0.3em]
Attributes to extract: \{attributes\}\\[0.3em]
URL: \{url\}\\
HTML (may be truncated):\\
\{html\}
\end{quote}

\section{Jev model notes}\label{app:jev}

Jev~\citep{jevblog} is accessed as \texttt{typesafe-ai/jev} through the Vercel AI Gateway. A call takes a free-form \emph{state} (a string, a nested JSON object, or an array) and a set of \emph{questions}; each question declares its type (one of \texttt{boolean}, \texttt{choice}, \texttt{score}) and a human-readable instruction, and the model returns a probability-weighted answer of the declared type (a probability for \texttt{boolean}, a distribution over named options for \texttt{choice}, a fractional position on an ordered scale for \texttt{score}). The three pipeline stages in Section~\ref{sec:system} correspond to:

\begin{itemize}
\item Pre-flight: one \texttt{choice} over \{\texttt{success}, \texttt{challenge}, \texttt{rate\_limited}, \texttt{empty}, \texttt{error}\}, called with the HTTP response headers and the first 2{,}000 characters of the body as state.
\item Quality: one \texttt{score} over the ordered levels \{\texttt{broken}, \texttt{degraded}, \texttt{healthy}\}, called with the deterministic extractor's record plus a summary of which attributes are missing or empty.
\item Route: one \texttt{choice} over \{\texttt{http\_retry}, \texttt{browser\_render}, \texttt{proxy\_swap}, \texttt{human\_review}, \texttt{drop}\}, called only when pre-flight or quality is non-success/non-healthy.
\end{itemize}

Each call runs with \verb|maxRetries = 2| and an abort signal at 10 seconds. The provider's gateway returns per-call cost and latency metadata which we read into the per-page record. We do not have access to Jev's training data or exact architecture; the Vercel AI Gateway documentation lists the model as a structured-decision product from TypeSafe AI.

\end{document}